\documentclass[11pt]{article}
 
\usepackage[utf8]{inputenc}
\usepackage[english]{babel}
\usepackage{amsmath, amsthm, amsfonts, amssymb, slashed, url}
\usepackage{graphicx}
\usepackage{color}
\usepackage[a4paper,margin=2.8cm]{geometry}
\usepackage{authblk} 
 
\newtheorem{theorem}{Theorem}

\theoremstyle{definition}
\newtheorem{remark}[theorem]{Remark}
 
\title{\bf Upper bound on the protected zero-mode degeneracy in chirally stacked multilayer graphene}
 
\author{Lucas Sourrouille}
\affil{UNRN-CONICET, Anasagasti 1463 (8400), Bariloche, Rio Negro, Argentina \\ \texttt{lsourrouille@conicet.gov.ar}}
 
\date{\today}
 
\begin{document}
 
\maketitle
 
\begin{abstract}
We revisit the counting of zero-energy states of chirally stacked
multilayer graphene in a perpendicular magnetic field of finite flux
$\Phi$, in the setting of the Aharonov--Casher theorem, that is, on the infinite
plane, with a regular field of compact support. We show that the number
of square-integrable zero modes of a $k$-layer is $D_k = kN - k(k-1)/2$
for $k \le N$, where $N$ is the integer part of $\Phi/\Phi_0$, so that
each additional layer contributes one zero mode fewer than the
preceding one. In particular, the bilayer supports $2N-1$ zero modes,
and not $2N$ as commonly stated in the literature. The degeneracy saturates once the number of layers reaches $N$ and is bounded above by $N(N+1)/2$, a quantity fixed by the magnetic flux alone.
We note that our result differs from the count of zero-energy modes on
a compact manifold, where the index theorem applies. The discrepancy
originates in the normalisability condition on the infinite plane: some
zero-energy solutions that would be admissible on a compact manifold
fail to be square integrable at infinity, and each added layer loses one
more state than the preceding one. In addition, we show that there is
no conflict with the topological protection of the
zero-energy level, so that our
result corrects the value of the protected number without weakening its
robustness. 
Finally, we show that for Bernal stacking the degeneracy grows
without bound as $kN - \lfloor k/2 \rfloor$, and no saturation occurs,
leaving the count beyond two layers dependent on the stacking configuration.
\end{abstract}

\normalsize
 
\vspace{1cm}
\section{Introduction}
\label{sec:intro}

One of the most distinctive features of graphene in a perpendicular
magnetic field is the existence of a Landau level pinned at zero
energy. Unlike the excited levels, whose positions and widths are
sensitive to the detailed profile of the field, the zero-energy level
is remarkably robust. This indicates that its degeneracy depends on the total magnetic flux
alone, and that it is not modified by arbitrary inhomogeneities of the field. This
robustness is not an approximation but an exact property of the
two-dimensional Dirac--Weyl Hamiltonian, established by Aharonov and
Casher \cite{ahronov}. The theorem has since been revisited in several
directions, including 
the role of gauge freedom in its formulation \cite{Sou24}.
For a
regular magnetic field of finite flux $\Phi$ on the infinite plane, the
number of normalisable zero-energy states equals the integer part $N$
of $\Phi/\Phi_0$, with $\Phi_0$ the flux quantum, and all of them carry
a single (pseudo)spin projection. In the context of graphene this
result acquired renewed importance with the observation that suspended
samples are not flat. The static corrugations, or ripples, couple to the
electrons as an effective pseudomagnetic field \cite{Kats2}, so that
the Aharonov--Casher theorem explains why the zero-energy peak in the
density of states is anomalously sharp while the other Landau levels
are smeared by the disorder.

The extension of this picture to few-layer systems was carried out in
two influential works. Katsnelson and Prokhorova \cite{Katsnelson}
proved, by means of the Atiyah--Singer index theorem on a compact
manifold, that bilayer graphene supports exactly twice as many
zero-energy states as the monolayer. Kailasvuori \cite{Kai} extended
the analysis to multilayers and to the plane, constructing the zero
modes explicitly in the Aharonov--Casher fashion, and concluded that a
$k$-layer with chiral (rhombohedral) stacking supports $kN$ zero modes, which implies $k$ times the monolayer count. This multiplicative rule has since become the standard
statement in the literature \cite[Sec.~2.5]{Kats2}.

In this paper we show that, on the infinite plane and for a field of
finite flux, the original setting of Aharonov and Casher, the
multiplicative rule does not hold.
Instead, the correct count for a chirally
stacked $k$-layer is
\begin{equation}
  D_k \;=\; kN - \frac{k(k-1)}{2} ,
  \qquad k\le N ,
  \nonumber
\end{equation}
so that each added layer contributes one zero mode fewer than the
preceding one. In particular the bilayer supports $2N-1$ zero modes,
not $2N$. Moreover, the degeneracy saturates once the number of
layers reaches $N$: no further normalisable zero mode can be
constructed, and
\begin{equation}
  D_k \;\le\; \frac{N(N+1)}{2}
  \qquad\text{for every } k .
  \nonumber
\end{equation}
The zero-mode degeneracy of a chiral multilayer is thus bounded by a
quantity fixed by the magnetic flux alone.
The origin of this bound on the degeneracy of the zero-energy modes lies in the fact that
the zero modes of a chiral $k$-layer are of the form
$z^{\,\kappa}\bar z^{\,m}e^{-\lambda}$ with $0\le\kappa\le k-1$, and, then, the
normalisability at infinity bounds the full radial degree $\kappa+m$,
not the degree $m$ of the antiholomorphic factor alone.
Bounding $m$
and multiplying by the number of branches yields $kN$; bounding
$\kappa+m$, as normalisability actually requires, yields $D_k$. We
develop this point in detail, taking care to establish that the
solutions considered exhaust the kernel of the multilayer Hamiltonian,
so that the result is a genuine count and not a lower bound.

Finally, we show that
our result does not contradict the index-theorem analysis of
Ref.~\cite{Katsnelson}, which is exact on a compact manifold.
Whereas on a compact manifold Dirac operators retain the Fredholm property, on the infinite plane these operators lose this property, and thus the number of square-integrable zero modes detaches from the index.
What fails on the plane is the identification of the protected number
with the index, and with it the multiplicativity in the number of
layers. We also find that beyond two layers the count depends on the
stacking configuration: Bernal multilayers, which decompose into
independent bilayer blocks, show no saturation.

The paper is organised as follows. In Sec.~\ref{5v} we review the
Aharonov--Casher construction for the monolayer, separating explicitly
the two conditions, regularity at the origin and normalisability at
infinity. Section
\ref{sec:bilayer} treats the bilayer. There, we obtain the general solution of
the zero-mode equation, prove its completeness, and derive the count
$2N-1$. Section \ref{sec:multilayer} extends the analysis to $k$
chirally stacked layers, establishes the bound and
contrasts chiral with Bernal stacking. Section \ref{sec:index}
discusses the relation to the index-theorem counts and the reason for
their failure on the infinite plane. Conclusions are presented in
Sec.~\ref{sec:conclusions}.

\section{The Aharonov-Casher theorem}
\label{5v}
We begin by considering a two-dimensional Dirac-Weyl model. The Hamiltonian is described by
\begin{equation}
H= \sigma^i p_i = (\sigma^1 p_1 +  \sigma^2 p_2)\;,
\label{H1}
\end{equation}
where the $\sigma^i$ $(i =1,2)$
are the Pauli matrices,
\begin{eqnarray}
\sigma^1 =\left( \begin{array}{cc}
0 & 1 \\
1 & 0 \end{array} \right)
\,,
\;\;\;\;\;\
\sigma^2 =\left( \begin{array}{cc}
0 & -i \\
i & 0 \end{array} \right)
\end{eqnarray}
and $p_i =-i\partial_i$ is the two-dimensional momentum operator. Therefore we can write the massless Dirac-Weyl equation as
\begin{equation}
\sigma^i p_i \Theta (x, y, t) = i\partial_t \Theta (x, y, t)
\label{eq:timedep}
\end{equation}
where $\Theta (x, y, t)$ is a two-component spinor
\begin{equation}
\Theta=(\theta_a,\theta_b)^T
\end{equation}
In this paper we are interested in stationary states, so that we propose a
solution of the form
\begin{eqnarray}
\Theta (x, y, t) = e^{-iEt} \Psi (x, y)\;,
\end{eqnarray}
Thus, we arrive at
\begin{equation}
\sigma^i p_i \Psi (x, y) = E \Psi (x, y)
\label{1dw}
\end{equation}
When the charged particle interacts with 
a magnetic field along the $z$ direction, the momentum operator $p_i$ must be replaced by the covariant
derivative; $D_{i}= -i\partial_{i} +A_{i}$ $(i =x,y)$, where $A_{i}$ are components of the vector potential. In terms of the vector potential the magnetic field may be read as
\begin{equation}
B=\partial_x A_y -\partial_y A_x
\label{mag}
\end{equation}
Then, instead of the equation (\ref{1dw}) we have,
\begin{equation}
\sigma^i D_i \Psi (x, y) = E \Psi (x, y)
\label{2dw}
\end{equation}
Developing this equation we arrive at
\begin{eqnarray}
\Big[(-i\partial_x  -\partial_y ) + (A_x -i A_y) \Big]\psi_b = E \psi_a
\label{eqm1}
\end{eqnarray}
\begin{eqnarray}
\Big[(-i\partial_x  + \partial_y )+ (A_x +i A_y) \Big]\psi_a = E \psi_b
\label{eqm2}
\end{eqnarray}
where $\psi_a$ and $\psi_b$ are the components of the spinor $\Psi$.
\\
Here it is convenient to introduce the chiral combinations
\begin{equation}
  \Pi_\pm \;=\; D_1 \pm i D_2 ,
  \qquad\text{so that}\qquad
  \sigma^iD_i=
  \begin{pmatrix} 0 & \Pi_- \\ \Pi_+ & 0 \end{pmatrix}.
  \label{eq:Pipm}
\end{equation}
In terms of the complex coordinate
\begin{equation}
  z = x+iy ,
  \qquad
  \partial_z=\tfrac12(\partial_x-i\partial_y),
  \qquad
  \partial_{\bar z}=\tfrac12(\partial_x+i\partial_y).
  \label{eq:z}
\end{equation}
Thus, we can write 
\begin{equation}
\Pi_- = -2i\partial_z + A_-,
  \qquad
 \Pi_+ = -2i\partial_{\bar z} + A_+ 
\end{equation}
where $A_\pm = A_x\pm iA_y$
\\
We can construct explicitly the solutions for zero energy. For this we will follow the work of Aharonov and Casher \cite{ahronov}. Aharonov and Casher start from two hypotheses. 
\begin{itemize}
\item[(H1)] $B$ is smooth, bounded and of compact support, with total
  flux
  $\displaystyle \Phi=\int d^2r\, B(\mathbf r)$ finite and non-zero.
  In particular $B$ has no singular (Aharonov--Bohm) contribution.
\item[(H2)] The vector potential is taken in the Coulomb gauge,
  $\nabla\cdot \mathbf A=0$, so that a scalar potential
  $\lambda(x,y)$ exists with
  \begin{equation}
    A_x=-\partial_y\lambda ,
    \qquad
    A_y=\partial_x\lambda ,
    \qquad
    \nabla^2\lambda = B .
    \label{eq:lambda}
  \end{equation}
\end{itemize}

Hypothesis $(H1)$ guarantees that the solution of \eqref{eq:lambda},
\begin{equation}
  \lambda(\mathbf r)=\frac{1}{2\pi}\int d^2r'\,
  \ln\!\Big(\frac{|\mathbf r-\mathbf r'|}{r_0}\Big)\,B(\mathbf r') ,
  \label{eq:lambda-sol}
\end{equation}
is smooth on the whole plane, and that outside the support of $B$
\begin{equation}
  \lambda(\mathbf r) \;=\; \frac{\Phi}{2\pi}\,\ln\!\Big(\frac{r}{r_0}\Big)
  \;+\;O(r^{-1}) ,
  \qquad r\to\infty .
  \label{eq:lambda-asymp}
\end{equation}
The constant $r_0$ is arbitrary and only fixes the normalisation of
$\lambda$. 
\\
From \eqref{eq:lambda} we find that $A_-$ and $A_+$ may be expressed as
\begin{align}
A_-&=-2i\,\partial_z\lambda
, \nonumber\\
A_+&=2i\,\partial_{\bar z}\lambda
\end{align}
Then, applying the operators $\Pi_{\pm}$ to $\psi_{a,b}$, we arrive at
\begin{align}
  \Pi_-\psi_b &= -2i\Big(\partial_z \psi_b +(\partial_z\lambda)\psi_b\Big)
              = -2i\,e^{-\lambda}\,\partial_z\,(e^{\lambda}\psi_b), \nonumber\\
  \Pi_+ \psi_a &= -2i\Big(\partial_{\bar z}\psi_a -(\partial_{\bar z}\lambda)\psi_a\Big) = -2i\,e^{\lambda}\,\partial_{\bar z}\,(e^{-\lambda}\psi_a) .
  \label{eq:factorised}
\end{align}
In this way, the  equations (\ref{eqm1}) and (\ref{eqm2}) for zero energy solutions may be rewritten as 
\begin{eqnarray}
\Pi_-\psi_b = 0
\label{eq:zm-b}
\end{eqnarray}
\begin{eqnarray}
\Pi_+\psi_a = 0
\label{eq:zm-a}
\end{eqnarray}
By \eqref{eq:factorised} these are equivalent to
\begin{equation}
  \partial_z\big(e^{\lambda}\psi_b\big)=0 ,
  \qquad
  \partial_{\bar z}\big(e^{-\lambda}\psi_a\big)=0 ,
  \label{eq:holo}
\end{equation}
It is thus natural to define 
\begin{equation}
  f_b \;:=\; e^{\lambda}\,\psi_b ,
  \qquad
  f_a \;:=\; e^{-\lambda}\,\psi_a .
  \label{eq:substitution}
\end{equation}
Here, it is important to note
that \eqref{eq:substitution} is not an ansatz. Since
$e^{\pm\lambda}$ is smooth and nowhere vanishing, \eqref{eq:substitution}
is a bijective change of variables. Then, the equations \eqref{eq:holo} read in terms of \eqref{eq:substitution} as, 
\begin{equation}
  \partial_z f_b = 0 ,
  \qquad
  \partial_{\bar z} f_a = 0 .
  \label{eq:reduced}
\end{equation}
Equations \eqref{eq:reduced} are the Cauchy--Riemann conditions for
$f_b$ regarded as a function of $\bar z$ and for $f_a$ as a function of
$z$. Their general solution is therefore an arbitrary antiholomorphic
$f_b=f_b(\bar z)$ and an arbitrary holomorphic $f_a=f_a(z)$, so that
the solutions of equations (\ref{eq:zm-b}) and (\ref{eq:zm-a}) are
\begin{equation}
  \psi_b=f_b(\bar z)\,e^{-\lambda} ,
  \qquad
  \psi_a=f_a(z)\,e^{+\lambda} .
  \label{eq:monolayer-sol}
\end{equation}
Equation \eqref{eq:monolayer-sol} is the general solution of the
differential equation, but not every such function represents an
admissible physical state. Two further and logically independent
requirements must be imposed, which we shall refer to throughout as
\begin{itemize}
\item[\textbf{(R)}] \emph{Regularity}: $\Psi$ must solve
  \eqref{eq:zm-b} and \eqref{eq:zm-a} on the whole plane, the origin included;
\item[\textbf{(N)}] \emph{Normalisability}: $\Psi$ must be square
  integrable, $\int d^2r\,|\Psi|^2<\infty$.
\end{itemize}
Condition $\textbf{(R)}$ constrains the behaviour at the origin and condition $\textbf{(N)}$
the behaviour at infinity. We keep them apart because their interplay
is the subject of this paper: in the monolayer they happen to restrict
one and the same integer, whereas for $k\ge2$ layers they do not.

\paragraph{(R) Regularity.}
By
(H1) the magnetic field is regular everywhere, so the solution must be
analytic on the whole plane, the origin included; that is, $f_b$ and
$f_a$ must be \emph{entire} functions. They are then given by a Taylor
series containing non-negative powers only,
\begin{equation}
  f_b(\bar z)=\sum_{m\ge 0} c_m\,\bar z^{\,m} ,
  \qquad
  f_a(z)=\sum_{m\ge 0} c'_m\,z^{\,m} ,
  \qquad m\in\mathbb{Z}_{\ge 0} .
  \label{eq:expansion}
\end{equation}
Negative powers are not admissible. Indeed
$\partial_z\bar z^{-1}=\pi\delta^{(2)}(\mathbf r)\neq0$, so $\bar
z^{-1}$ fails to solve \eqref{eq:reduced} at the origin.

\paragraph{(N) Normalisability.}
By \eqref{eq:lambda-asymp}, $e^{\mp\lambda}\sim (r/r_0)^{\mp\Phi/2\pi}$ as $r\to\infty$, so that 
\begin{eqnarray}
\psi_{b,a} \sim f_{b,a}\, (r/r_0)^{\mp\Phi/2\pi}
\label{sol}
\end{eqnarray}
Since an
entire function cannot decay in all directions at infinity, at most
one of the two components of \eqref{eq:monolayer-sol} can be square
integrable, and which one is fixed by the sign of $\Phi$: the lower
component $\psi_b$ for $\Phi>0$, the upper one $\psi_a$ for $\Phi<0$.
Zero modes therefore occur for a single (pseudo)spin projection.
 
From now on we take $\Phi>0$, so that $\psi_a\equiv0$; the case
$\Phi<0$ follows by the substitution $z\leftrightarrow\bar z$,
$a\leftrightarrow b$. For the monomial $f_b=\bar z^{\,m}$ one has
$|\psi_b|\sim r^{m}(r/r_0)^{-\Phi/2\pi}$, hence
\begin{equation}
  |\psi_b|^2 \;\simeq\; r_0^{\,\Phi/\pi}\;r^{\,2m-\Phi/\pi} ,
  \qquad r\to\infty .
  \label{eq:psi-squared}
\end{equation}
Let $R$ be a radius large enough to contain the support of $B$, so that
\eqref{eq:psi-squared} holds for $r>R$. In polar coordinates
$d^2r=r\,dr\,d\theta$, and since the integrand is independent of
$\theta$ the angular integration merely contributes a factor $2\pi$, so
that we may split
\begin{equation}
  \int d^2r\,|\psi_b|^2
  \;=\; 2\pi\!\int_0^{R}\!\! |\psi_b|^2\,r\,dr
  \;+\; 2\pi\!\int_R^{\infty}\!\! |\psi_b|^2\,r\,dr .
  \label{eq:norm-split}
\end{equation}
The first term is finite: by (R) the integrand is regular and the
domain of integration is bounded. The convergence of
\eqref{eq:norm-split} is therefore decided by the second term alone,
where \eqref{eq:psi-squared} may be used:
\begin{equation}
  \int_R^{\infty}\!\! |\psi_b|^2\,r\,dr
  \;\sim\; r_0^{\,\Phi/\pi}\!\int_R^{\infty}\!\! r^{\,2m-\Phi/\pi}\;r\,dr
  \;=\; r_0^{\,\Phi/\pi}\!\int_R^{\infty}\!\! r^{\,2m-\Phi/\pi+1}\,dr .
  \label{eq:norm-integral}
\end{equation}
Note the extra power of $r$ supplied by the measure. The integral
\eqref{eq:norm-integral} converges if and only if its exponent is
\emph{strictly} smaller than $-1$,
\begin{equation}
  2m+1-\frac{\Phi}{\pi} \;<\; -1 ,
  \label{eq:exponent-condition}
\end{equation}
the value $-1$ being excluded because $\int_R^{\infty} r^{-1}dr$
diverges logarithmically. Rearranging \eqref{eq:exponent-condition},
\begin{equation}
  2m \;<\; \frac{\Phi}{\pi}-2
  \qquad\Longrightarrow\qquad
  m \;<\; \frac{\Phi}{2\pi}-1 .
  \label{eq:norm-condition}
\end{equation}

It is now convenient to introduce the notation
\begin{equation}
  \frac{\Phi}{2\pi} \;=\; N+s ,
  \qquad
  N=\Big[\frac{\Phi}{2\pi}\Big] ,
  \qquad 0<s<1 ,
  \label{eq:flux-param}
\end{equation}
where $N$ denotes the integer part of $\Phi/2\pi$ and $s$ its
fractional part.  Unless stated otherwise we assume that the flux is
not an integer multiple of $\Phi_0 = 2\pi$, so that $s\neq0$; the exceptional
case is discussed in Remark~\ref{rem:integer-flux} below. Condition
\eqref{eq:norm-condition} then reads
\begin{equation}
  m \;<\; N+s-1 .
  \label{eq:norm-Ns}
\end{equation}
Since $m$ is an integer and $0<s<1$, one has $N-1<N+s-1<N$, so the
largest value compatible with \eqref{eq:norm-Ns} is $m=N-1$. Combining
this upper bound, which comes from (N), with the lower bound supplied
by (R), we obtain
\begin{equation}
  0\;\le\; m \;\le\; N-1 .
  \label{eq:monolayer-window}
\end{equation}
Thus $m$ takes
$N$ distinct values, $m=0,1,\dots,N-1$, and the degeneracy of the zero
modes is $N$.
\\
Therefore,
under (H1)--(H2) and for $\Phi>0$, the zero modes of the monolayer
Hamiltonian \eqref{H1} are spanned by
\begin{equation}
  \psi_b^{(m)}=\bar z^{\,m}e^{-\lambda} ,
  \qquad m=0,1,\dots,N-1 ,
  \qquad \psi_a\equiv 0 ,
\end{equation}
and their number is $D_1=N$.
\\
This is the Aharonov--Casher theorem of Ref.~\cite{ahronov}.
\\[0.3cm]
To conclude this section, we wish to highlight two points that are important for counting zero-energy modes and will be crucial to keep in mind for multilayer graphene.

\begin{remark}
\label{rem:integer-flux}
If the flux happens to be an integer multiple of $\Phi_0$, so that
$s=0$ in \eqref{eq:flux-param}, condition \eqref{eq:norm-condition}
becomes $m < N-1$, which implies that 
$0\;\le\; m \;\le\; N-2$. This means that there are $N-1$ zero-energy states. 
The state $m=N-1$, admissible for
every nearby value of the flux, becomes marginal there: it behaves as
$r^{-1}$, so that $\int d^2r\,|\psi_b|^2$ diverges logarithmically and
the state must be discarded. There is nothing discontinuous in this:
the degeneracy is the monotonic staircase
\begin{equation}
  D_1 \;=\; \Big\lceil \frac{\Phi}{2\pi}\Big\rceil-1 ,
  \label{eq:staircase}
\end{equation}
which simply steps up immediately \emph{after} each integer value of
$\Phi/\Phi_0$ rather than at it. One may also absorb the exceptional
case by writing $\Phi/2\pi=N+s$ with $0<s\le1$, as in
Ref.~\cite{Kai}. The integer-flux case is not a mere curiosity: it is
the only one that survives on a compact manifold, where the flux is
quantised, and the comparison between the two situations is taken up
in Sec.~\ref{sec:index}.
\end{remark}

\begin{remark}[The point at issue]
\label{rem:key}
In the monolayer the two conditions (R) and (N) constrain \emph{the
same} integer $m$, which plays simultaneously two roles: it is the
degree of the monomial, i.e. the radial growth exponent $|\bar
z^{\,m}|=r^{m}$, and (up to a sign) the angular momentum, $\bar
z^{\,m}=r^m e^{-im\theta}$. This coincidence is accidental and
peculiar to the monolayer. As we show in the next section, for $k\ge2$
layers the admissible functions are no longer monomials in $\bar z$
alone, and the radial exponent and the angular momentum become
independent.
\end{remark}

\section{Zero modes in bilayer graphene}
\label{sec:bilayer}
 
In the simplest approximation, bilayer graphene behaves as a zero-gap
semiconductor with parabolic touching of the electron and hole bands,
and its low-energy excitations are governed by the single-particle
Hamiltonian \cite{McCann,Novoselov2}
\begin{equation}
  H^{(2)} \;=\;
  \begin{pmatrix} 0 & \Pi_-^{\,2} \\[2pt] \Pi_+^{\,2} & 0 \end{pmatrix} ,
  \label{eq:H2}
\end{equation}
acting on the spinor $\Psi=(\psi_a,\psi_b)^T$, whose components now
refer to the two orbitals that remain after the interlayer dimerisation.
The zero-energy condition decouples the components exactly as before,
\begin{equation}
  \Pi_-^{\,2}\,\psi_b = 0 ,
  \qquad
  \Pi_+^{\,2}\,\psi_a = 0 .
  \label{eq:zm2}
\end{equation}
These equations may be reduced by using (\ref{eq:factorised}). Thus we can check easily that 
\begin{equation}
  \begin{split}
    \Pi_-^{\,2}\,\psi_b &= (-2i)\,e^{-\lambda}\,\partial_z\Big[ e^\lambda \Big(-2i e^{-\lambda} \partial_z (e^\lambda \psi_b)\Big)\Big] \\
     &= -4 e^{-\lambda} \partial_z^2(e^{\lambda} \psi_b)
  \end{split}
\end{equation}
Hence, the first equation of the set (\ref{eq:zm2}) is equivalent to
\begin{equation}
\partial_z^2 (e^{\lambda} \psi_b) =0
\end{equation}
In a similar way we obtain
\begin{equation}
  \begin{split}
    \Pi_+^{\,2}\,\psi_a = -4 e^{\lambda} \partial_{\bar z}^2(e^{-\lambda} \psi_a)=0
  \end{split}
\end{equation}
Then, adopting the very same change of variables
\eqref{eq:substitution} as in the monolayer, equations \eqref{eq:zm2}
become
\begin{equation}
  \partial_z^{\,2} f_b = 0 ,
  \qquad
  \partial_{\bar z}^{\,2} f_a = 0 .
  \label{eq:reduced2}
\end{equation}

The functions $f_b$ and $f_a$ are defined exactly as in
\eqref{eq:substitution}; the number of layers does not enter the
definition, and affects only the order of the differential equation
satisfied by $f_{a,b}$.

\vspace{0.1cm}
The general solution of \eqref{eq:reduced2} is obtained as follows.
Recalling that $\partial_z=\tfrac12(\partial_x-i\partial_y)$, we have
\begin{equation}
  \partial_z\, z = 1 ,
  \qquad
  \partial_z\,\bar z = 0 ,
  \label{eq:wirtinger}
\end{equation}
so that $\partial_z$ differentiates with respect to $z$ while treating
$\bar z$ as a constant. Set $u:=\partial_z f_b$. Then $\partial_z u=0$,
which is the monolayer equation \eqref{eq:reduced}, so that
$u=h(\bar z)$ for some function of $\bar z$ alone. Integrating with
respect to $z$ at fixed $\bar z$, and using $\partial_z z=1$, gives
\begin{equation}
  f_b(z,\bar z) \;=\; g(\bar z) \;+\; z\,h(\bar z) ,
  \label{eq:bianalytic}
\end{equation}
the integration ``constant'' $g$ being any function annihilated by
$\partial_z$, that is, any function of $\bar z$. Conversely, every
function of the form \eqref{eq:bianalytic} satisfies
$\partial_z^2 f_b=0$, by \eqref{eq:wirtinger}. Hence
\eqref{eq:bianalytic} is the general solution, and not merely a family
of particular solutions: no zero mode escapes it, which is what allows
the zero modes to be counted rather than merely exhibited.
Functions satisfying \eqref{eq:reduced2} are known as \emph{bianalytic},
or polyanalytic of order two; \eqref{eq:bianalytic} exhibits them as an
analytic function plus $z$ times another one. 
\\
Condition (R) requires $g$ and $h$ to be entire functions
of $\bar z$, by the same argument as before: a negative power
$\bar z^{-1}$ would produce a delta function at the origin and hence
solve \eqref{eq:reduced2} only in the presence of a singular flux line,
which (H1) excludes. Expanding both $g$ and $h$ in Taylor series with non-negative powers
only, we conclude that the solutions admissible at the origin are
spanned by the monomials
\begin{equation}
  f_b \;=\; z^{\,\kappa}\,\bar z^{\,m} ,
  \qquad \kappa\in\{0,1\} ,
  \qquad m\in\mathbb{Z}_{\ge 0} .
  \label{eq:basis2}
\end{equation}
The branch $\kappa=0$ reproduces the monolayer zero modes of
Sec.~\ref{5v}, while the branch $\kappa=1$ is new to the bilayer.

\subsection{Admissible states and degeneracy}
 
The monomials \eqref{eq:basis2} carry a definite angular
momentum, since in polar coordinates
\begin{equation}
 f_b = z^{\,\kappa}\,\bar z^{\,m} \;=\; r^{\,\kappa+m}\,
  e^{\,i(\kappa-m)\theta} ,
  \label{eq:polar-monomial}
\end{equation}
As seen in Section \ref{5v}, the zero-energy solutions, for $r \to \infty$, are given by formula (\ref{sol}). Thus, for the bilayer case, the zero-energy modes $\psi_b$ will be of the form:
\begin{eqnarray}
\psi_{b} \sim \, r^{\,\kappa+m}\,
  e^{\,i(\kappa-m)\theta} (r/r_0)^{-\Phi/2\pi}
\label{sol1}
\end{eqnarray}
which implies  $|\psi_b|\sim r^{\,p}(r/r_0)^{-\Phi/2\pi}$, where $p =\kappa + m$.
\\
The
computation leading from \eqref{eq:psi-squared} to
\eqref{eq:monolayer-window} may now be repeated verbatim with $m$
replaced by $p$, and yields
\begin{equation}
  0\;\le\; p \;\le\; N-1 .
  \label{eq:bilayer-window}
\end{equation}
Counting the admissible monomials is now immediate. For $\kappa=0$ one
has $p=m$, so that $m=0,1,\dots,N-1$, giving $N$ states --- the
monolayer result. For $\kappa=1$ one has $p=m+1$, so that
\eqref{eq:bilayer-window} requires $m=0,1,\dots,N-2$, giving $N-1$
states. Adding the two branches we obtain the degeneracy of the zero
modes of the Hamiltonian \eqref{eq:H2},
\begin{equation}
  D_2 \;=\; N + (N-1) \;=\; 2N-1 .
  \label{eq:D2}
\end{equation}
The state missing from the naive count $2N$, as performed in Ref.~\cite{Kai}, is
\begin{equation}
  \psi_b \;=\; z\,\bar z^{\,N-1}\,e^{-\lambda} ,
  \label{eq:excluded}
\end{equation}
the last member of the branch $\kappa=1$. It solves \eqref{eq:zm2} and
is regular at the origin, so it satisfies (R); but its radial exponent
is $p=N$, one unit above the bound \eqref{eq:bilayer-window}, and it
therefore fails (N). It is instructive to see this directly: taking for
definiteness $\Phi/2\pi=N+s$ with $0<s<1$, one has
$|\psi_b|\sim r^{N}(r/r_0)^{-N-s}$, whence
\begin{equation}
  \int_R^{\infty}\!|\psi_b|^2\,r\,dr
  \;\sim\; r_0^{\,2N+2s}\!\int_R^{\infty}\! r^{\,-2s+1}\,dr .
\label{i1}  
\end{equation}
Convergence of (\ref{i1}) would require $s>1$, which is incompatible
with $0<s<1$ (and with $s=0$ at integer flux). The integral therefore
diverges, and the state (\ref{eq:excluded}) must be discarded, since it
does not satisfy condition (N).
\vspace{0.3cm}

It is frequently stated that the bilayer Hamiltonian possesses twice as
many zero modes as the monolayer one, i.e. $2N$ rather than $2N-1$. The normalisability
criterion of Sec.~\ref{5v} bounds the \emph{degree} of the analytic
function multiplying $e^{-\lambda}$; when it is applied to the bilayer
solutions \eqref{eq:basis2}, that degree is $\kappa+m$ and not $m$
alone, because the factor $z^{\,\kappa}$ contributes to the modulus just
as $\bar z^{\,m}$ does, as \eqref{eq:polar-monomial} shows. Bounding $m$
instead of $\kappa+m$, and multiplying the resulting count by the number
of branches, yields $2N$. It is important to note that the construction of the
solutions in Ref.~\cite{Kai} is correct; it is only their classification
as square integrable that requires the above amendment. We return in
Sec.~\ref{sec:index} to the reason why the present result, which
concerns the infinite plane, does not contradict the index-theorem
count of Ref.~\cite{Katsnelson} on a compact manifold.

\section{Zero modes in multilayer graphene}
\label{sec:multilayer}
 
The analysis of the previous section extends to an arbitrary number of
layers with no essential modification, and leads to a bound on the
degeneracy that has no counterpart in the monolayer or bilayer cases.
 
With the simplest approximation for the interlayer tunnelling, a
rhombohedrally (chirally) stacked $k$-layer is described at low
energies by the effective Hamiltonian \cite{Min,Kai}
\begin{equation}
  H^{(k)} \;=\;
  \begin{pmatrix} 0 & \Pi_-^{\,k} \\[2pt] \Pi_+^{\,k} & 0 \end{pmatrix} ,
  \label{eq:Hk}
\end{equation}
which reduces to \eqref{H1} for $k=1$ and to \eqref{eq:H2} for $k=2$.
The zero-energy condition again decouples the two components,
\begin{equation}
  \Pi_-^{\,k}\,\psi_b = 0 ,
  \qquad
  \Pi_+^{\,k}\,\psi_a = 0 .
  \label{eq:zmk}
\end{equation}

Iterating the factorisation \eqref{eq:factorised} exactly as in the
bilayer case, the factors $e^{\lambda}e^{-\lambda}$ generated at each
step cancel one another, so that
\begin{equation}
  \Pi_-^{\,k}\,\psi_b \;=\; (-2i)^k\,e^{-\lambda}\,
  \partial_z^{\,k}\big(e^{\lambda}\psi_b\big) ,
  \label{eq:factorisedk}
\end{equation}
and similarly for $\Pi_+^{\,k}$. With the same change of variables
\eqref{eq:substitution}, equations \eqref{eq:zmk} become
\begin{equation}
  \partial_z^{\,k} f_b = 0 ,
  \qquad
  \partial_{\bar z}^{\,k} f_a = 0 .
  \label{eq:reducedk}
\end{equation}
The number of layers enters only through the order of the equation.

Since $\partial_z$ treats $\bar z$ as a constant, \eqref{eq:reducedk}
is the two-dimensional analogue of $y^{(k)}=0$, whose solutions are the
polynomials of degree $k-1$. Accordingly, the general solution of
$\partial_z^{\,k}f_b=0$ is
\begin{equation}
  f_b(z,\bar z) \;=\; \sum_{\kappa=0}^{k-1} z^{\,\kappa}\,h_\kappa(\bar z) ,
  \label{eq:polyanalytic}
\end{equation}
with $h_0,\dots,h_{k-1}$ arbitrary functions of $\bar z$ alone; such
functions are called polyanalytic of order $k$ \cite{LuSeradjeh}. That
\eqref{eq:polyanalytic} exhausts the solutions follows by induction on
$k$. The case $k=1$ is the monolayer equation \eqref{eq:reduced}.
Assuming the result for $k-1$, let $f_b$ satisfy $\partial_z^{\,k}f_b=0$
and set $u:=\partial_z^{\,k-1}f_b$; then $\partial_z u=0$, so that
$u=h_{k-1}(\bar z)$ for some function of $\bar z$ alone. The function
$f_b-\frac{z^{k-1}}{(k-1)!}h_{k-1}(\bar z)$ is then annihilated by
$\partial_z^{\,k-1}$ and, by the inductive hypothesis, is of the form
\eqref{eq:polyanalytic} with $\kappa\le k-2$. Conversely, every function
of the form \eqref{eq:polyanalytic} is annihilated by
$\partial_z^{\,k}$, since $\partial_z^{\,k}z^{\,\kappa}=0$ for
$\kappa\le k-1$.
 
Condition (R) requires each $h_\kappa$ to be entire, for the reason
already given: a negative power of $\bar z$ would introduce a delta
function at the origin, which (H1) excludes. Expanding the $h_\kappa$ in
Taylor series with non-negative powers only, the solutions admissible at
the origin are spanned by the monomials
\begin{equation}
  f_b \;=\; z^{\,\kappa}\,\bar z^{\,m} ,
  \qquad 0\le\kappa\le k-1 ,
  \qquad m\in\mathbb{Z}_{\ge 0} .
  \label{eq:basisk}
\end{equation}
Thus, the solutions of \eqref{eq:reducedk} form a family labelled by
the indices $\kappa$ and $m$. The index $\kappa$ labels the branch,
each branch being made available by a successive layer, whereas the
index $m$ labels the states within a given branch.
Each value of $\kappa$ defines a branch of solutions; the branch
$\kappa=0$ is the monolayer one, and each additional layer makes one
further branch available.
 
\subsection{Degeneracy, bound and saturation}
Here we are interested in establishing the allowed values of $m$ for
each branch labelled by $\kappa$. Following the procedure of
Sec.~\ref{sec:bilayer}, we write $f_b$ as in \eqref{eq:polar-monomial},
so that the corresponding zero modes read
\begin{equation}
  \psi_b = r^{\,\kappa+m}\,
  e^{\,i(\kappa-m)\theta}  e^{-\lambda}
\end{equation}
Again, if we take the limit $r \to \infty$, the zero-energy states take the form of the formula (\ref{sol1}), so that 
\begin{equation}
 |\psi_b|\sim r^{\,p}(r/r_0)^{-\Phi/2\pi} 
\end{equation}
with $p = \kappa + m$.
\\
The normalisability
analysis of Sec.~\ref{5v} therefore applies verbatim with $m$ replaced
by $p$, and gives
\begin{equation}
  0\;\le\; p \;\le\; N-1 .
  \label{eq:window-k}
\end{equation}
It remains to check that the square-integrable zero modes are exactly
the linear combinations of the admissible monomials, i.e.\ that no
combination of non-admissible monomials, finite or infinite, can be
normalisable. For $r>R$ the weight $e^{-2\lambda}$ is bounded above and
below by constant multiples of $(r/r_0)^{-\Phi/\pi}$, by
\eqref{eq:lambda-asymp}. Writing a general solution as
$f_b=\sum_{\kappa,m}c_{\kappa m}z^{\kappa}\bar z^{\,m}$ and using
\eqref{eq:polar-monomial}, the angular integration on each circle
separates the contributions of different angular momenta
$\ell=\kappa-m$, so that the norm outside $r=R$ is comparable to
\begin{equation}
  2\pi\sum_\ell \int_R^\infty |g_\ell(r)|^2\, r^{1-\Phi/\pi}\,dr ,
  \qquad
  g_\ell(r)=\sum_{\kappa} c_{\kappa,\kappa-\ell}\, r^{2\kappa-\ell}.
\end{equation}
Each $g_\ell$ is a finite sum of distinct powers of $r$, the largest of
which dominates at infinity. Hence the norm is finite if and only if
every monomial with $c_{\kappa m}\neq0$ satisfies $\kappa+m\le N-1$:
the normalisable kernel is spanned by the admissible monomials.

As in the bilayer case, the important point is that the bound \eqref{eq:window-k} is fixed by the
magnetic flux alone and does not depend on $k$. Adding layers makes new
branches available, but it does not enlarge the window of admissible
radial exponents.

In the branch $\kappa$ one has
$p=\kappa+m$, so that \eqref{eq:window-k} requires
$m=0,1,\dots,N-1-\kappa$. That means there are  $N-\kappa$ independent zero-energy states for the branch $\kappa$, provided $\kappa\le N-1$. When $\kappa = N-1$, equation (\ref{eq:window-k}) becomes
\begin{equation}
  0\;\le\; N-1+m \;\le\; N-1 ,
  \label{eq:window-top}
\end{equation}
so that $m=0$, which implies that this branch contributes a single zero mode. Hence, above this branch it is not possible to generate new zero-energy modes.

Summing over the available
branches,
\begin{equation}
 D_k = N + (N-1) + \dots + \big(N-\min(k,N)+1\big)
    = \sum_{\kappa=0}^{\min(k,N)-1}(N-\kappa) ,
  \label{eq:Dk-sum}
\end{equation}
or, equivalently
\begin{equation}
  D_k \;=\;
  \begin{cases}
    \;kN-\dfrac{k(k-1)}{2} , & k\le N , \\[12pt]
    \;\dfrac{N(N+1)}{2} , & k\ge N .
  \end{cases}
  \label{eq:Dk}
\end{equation}
For $k=1$ and $k=2$ this reproduces $D_1=N$ and $D_2=2N-1$.

Two consequences follow. First, each additional layer contributes one
zero mode fewer than the preceding one,
\begin{equation}
  D_k-D_{k-1} \;=\; N-k+1 \qquad (k\le N) ,
  \label{eq:increment}
\end{equation}
so that the degeneracy grows more slowly than the naive estimate $kN$,
the deficit $k(k-1)/2$ being independent of the flux. Second, and more
importantly, the increment decreases to one at $k=N$ and vanishes
beyond: once the number of layers reaches $N$, no further square-integrable zero
mode can be constructed, and
\begin{equation}
  D_k \;\le\; \frac{N(N+1)}{2}
  \qquad\text{for every } k .
  \label{eq:bound}
\end{equation}

The degeneracy of the zero-energy level in chirally stacked multilayer
graphene is thus bounded from above by a quantity determined solely by
the magnetic flux. The physical content of \eqref{eq:bound} is that the
flux, and not the number of layers, is the finite resource: additional
layers can only redistribute it among branches, and once every
admissible radial exponent $p=0,1,\dots,N-1$ has been used by some
branch, further layers add nothing. Table~\ref{tab:degeneracy}
illustrates this for $N=4$.
 
\begin{table}[h]
\centering
\begin{tabular}{c|cccccc}
\hline
$k$ & 1 & 2 & 3 & 4 & 5 & 6 \\
\hline
$D_k$ & 4 & 7 & 9 & 10 & 10 & 10 \\
$kN$  & 4 & 8 & 12 & 16 & 20 & 24 \\
\hline
\end{tabular}
\caption{Degeneracy $D_k$ of the zero-energy level of a chirally
stacked $k$-layer, for $N=4$, compared with the naive count $kN$. The
degeneracy saturates at $N(N+1)/2=10$.}
\label{tab:degeneracy}
\end{table}
It is worth being explicit about where the bound \eqref{eq:bound} does
not apply. A uniform magnetic field violates hypothesis (H1): it has
unbounded support and infinite total flux, so that neither the
Aharonov--Casher construction nor the counting above covers it. In that
case the window \eqref{eq:window-k} never closes, every branch
contributes infinitely many states, and one recovers the familiar
statement that the lowest-Landau-level degeneracy per unit area of a
chirally stacked $k$-layer is $k$ times that of a monolayer. The two
statements are complementary rather than conflicting: the saturation
\eqref{eq:bound} arises precisely because the flux is finite. The
deficit $k(k-1)/2$ in \eqref{eq:Dk} does not grow with $N$, so that the
relative departure from the naive count $kN$ is of order $(k-1)/2N$ and
becomes negligible for large flux. The effect is therefore appreciable
only for localised fields carrying a few flux quanta, that is, for small
$N$ --- the regime relevant to the effective fields induced by ripples.

\subsection{Dependence on the stacking}
\label{sec:stacking}
 
The bound \eqref{eq:bound} has been obtained for chiral stacking, for
which the whole $k$-layer acts as a single operator $\Pi_-^{\,k}$ of
chirality $k$. This is not the only possibility, and it is instructive
to see how the counting is modified for the other common arrangement.
 
For a Bernal ($ABA\ldots$) stacked $k$-layer the effective low-energy
Hamiltonian is not of the form \eqref{eq:Hk}. In the simplest
approximation for the interlayer tunnelling, a change of basis brings it
to block-diagonal form \cite{Min,Koshino,Kai},
\begin{equation}
  H^{(k)}_{\mathrm{Bernal}} \;\simeq\;
  \begin{pmatrix}
    H^{(J_1)} &        &        &  \\
              & H^{(J_2)} &     &  \\
              &        & \ddots &  \\
              &        &        & H^{(J_n)}
  \end{pmatrix} ,
  \qquad
  \sum_{i=1}^{n} J_i = k ,
  \label{eq:bernal-blocks}
\end{equation}
all entries outside the diagonal blocks being zero. Each block
$H^{(J)}$ is the chiral Hamiltonian \eqref{eq:Hk} with $k$ replaced by
$J$, acting on its own two-component spinor; the constraint
$\sum_iJ_i=k$ states that the $n$ blocks together account for the $k$
layers. Every $J_i$ equals $2$, except for a single block with $J_i=1$
when $k$ is odd. Explicitly, the first few cases are
\begin{align}
  k=2:&\quad H^{(2)} , \nonumber\\
  k=3:&\quad H^{(2)} \;\text{and}\; H^{(1)} , \nonumber\\
  k=4:&\quad H^{(2)} \;\text{and}\; H^{(2)} , \nonumber\\
  k=5:&\quad H^{(2)} ,\; H^{(2)} \;\text{and}\; H^{(1)} ,
  \label{eq:bernal-examples}
\end{align}
so that a Bernal multilayer behaves at low energies as $\lfloor
k/2\rfloor$ independent bilayers, together with one isolated monolayer
when $k$ is odd.
 
Writing the spinor accordingly as
$\Psi=(\Psi_1,\Psi_2,\dots,\Psi_n)$, where $\Psi_i$ is the
two-component spinor acted upon by the $i$-th block, the zero-mode
condition $H^{(k)}_{\mathrm{Bernal}}\Psi=0$ separates into $n$
independent conditions,
\begin{equation}
  H^{(J_i)}\,\Psi_i \;=\; 0 ,
  \qquad i=1,\dots,n .
  \label{eq:bernal-zm}
\end{equation}
The zero-mode spaces of the blocks are therefore independent, and their
dimensions simply add. The essential point is
that every block is subject to the \emph{same} external field, and hence
to the same total flux $\Phi$: each block is characterised by the same
integer $N$ defined in \eqref{eq:flux-param}. Consequently each bilayer
block contributes $D_2=2N-1$ zero modes and each monolayer block
contributes $D_1=N$.
 
The counting is then immediate. If $k$ is even, \eqref{eq:bernal-blocks}
contains $k/2$ bilayer blocks and no monolayer block, so that
\begin{equation}
  D_k^{\,\mathrm{Bernal}}
  \;=\; \frac{k}{2}\,(2N-1)
  \;=\; kN-\frac{k}{2} .
  \label{eq:bernal-even}
\end{equation}
If $k$ is odd, it contains $(k-1)/2$ bilayer blocks and one monolayer
block, so that
\begin{equation}
  D_k^{\,\mathrm{Bernal}}
  \;=\; \frac{k-1}{2}\,(2N-1) + N
  \;=\; kN-\frac{k-1}{2} .
  \label{eq:bernal-odd}
\end{equation}
Both cases are summarised by
\begin{equation}
  D_k^{\,\mathrm{Bernal}} \;=\; kN-\Big\lfloor\frac{k}{2}\Big\rfloor .
  \label{eq:bernal}
\end{equation}
 
The contrast with \eqref{eq:Dk} is sharp. The two expressions agree for
$k=1$ and $k=2$, as they must, since a monolayer and a bilayer admit no
distinct stackings; but they differ from three layers on. For $k=3$,
\eqref{eq:bernal} gives $3N-1$, to be compared with $3N-3$ for chiral
stacking: a Bernal trilayer, being a bilayer plus a decoupled monolayer,
retains more zero modes than a chiral trilayer, in which the three
layers are forced to share a single window of radial exponents. More
importantly, the deficit in \eqref{eq:bernal} grows only linearly with
$k$, so that $D_k^{\,\mathrm{Bernal}}\simeq k(N-\tfrac12)$ is unbounded:
no saturation occurs. The reason is transparent from
\eqref{eq:bernal-blocks}: a Bernal multilayer does not act as a single
chiral operator of high order, but as a growing number of independent
bilayers, each of which sees the whole flux. Table~\ref{tab:stacking}
compares the two sequences.
 
\begin{table}[h]
\centering
\begin{tabular}{c|cccccc}
\hline
$k$ & 1 & 2 & 3 & 4 & 5 & 6 \\
\hline
chiral, Eq.~\eqref{eq:Dk}      & 4 & 7 & 9  & 10 & 10 & 10 \\
Bernal, Eq.~\eqref{eq:bernal}  & 4 & 7 & 11 & 14 & 18 & 21 \\
\hline
\end{tabular}
\caption{Zero-mode degeneracy of a $k$-layer for $N=4$, for chiral and
Bernal stacking. The two coincide up to two layers and diverge
afterwards; only the chiral sequence saturates.}
\label{tab:stacking}
\end{table}
 
We thus arrive at two conclusions. First, beyond two layers the degeneracy of the
zero-energy level is not independent of the stacking configuration, so
that the zero-mode count is not determined by the total flux and the
number of layers alone. Second, the bound \eqref{eq:bound} is to be
understood as a statement about chirally stacked multilayers; for Bernal
stacking no such bound exists.

\section{Relation to index theorems}
\label{sec:index}

The results of the preceding sections appear, at first sight, to be different from the established statements about zero modes in multilayer
graphene. Katsnelson and Prokhorova \cite{Katsnelson} proved that the
bilayer Hamiltonian supports exactly twice as many zero modes as the
monolayer one, a result obtained from the Atiyah--Singer index theorem
on a compact manifold. We now explain
why that conclusion and the counting of Secs.~\ref{sec:bilayer} and
\ref{sec:multilayer} are both correct. They refer to different spaces,
and the discrepancy between them is a boundary effect at infinity.

\subsection{Multiplicativity of the index  on a compact manifold}

The Atiyah--Singer theorem applies to elliptic operators with the
Fredholm property on a compact manifold of even dimension, such as the
torus obtained by imposing periodic boundary conditions
\cite{Nakahara}.
Ellipticity is an algebraic condition on the highest-order derivatives. By
replacing each $\partial_j$ by $i\xi_j$, the resulting symbol must
vanish only at $\xi=0$. The operator $\partial_z$ has symbol
$\tfrac{i}{2}(\xi_x-i\xi_y)$ and is therefore elliptic, and so are
$\Pi_\pm$ and their powers, since the gauge potential does not affect
the leading order. The practical consequence of ellipticity, which has
been used throughout this work without naming it, is that solutions are
smooth wherever the coefficients are. This is the reason why $f_b$ must
be entire and cannot carry poles.
\\
The Fredholm property is instead a
finiteness condition. An operator $T$ is Fredholm when both its kernel
and the kernel of $T^\dagger$ are finite dimensional, so that the
integer
\begin{equation}
  \mathrm{index}\,(T) \;=\; \dim\ker T \;-\; \dim\ker T^\dagger
  \label{eq:index-def}
\end{equation}
is well defined. The index (\ref{eq:index-def}) is invariant under continuous deformations of the
operator. Thus, the field profile may be deformed at will, which is
the mechanism behind the topological protection of the zero modes. On a
compact manifold every elliptic operator is automatically Fredholm, and
the Atiyah--Singer theorem identifies \eqref{eq:index-def} with a
topological invariant. For the Dirac operator on the torus the magnetic flux is necessarily
quantised, $\Phi/\Phi_0=M$ with $M$ an integer. Since
$\Pi_+=\Pi_-^\dagger$, the index of $\Pi_-$ is
\begin{equation}
  \mathrm{ind}\,(\Pi_-) = \dim\ker\Pi_- - \dim\ker\Pi_+ = n_b - n_a = M ,
\end{equation}
where $n_b$ ($n_a$) is the number of zero modes with $\psi_a=0$
($\psi_b=0$), for an inhomogeneous as well as for a homogeneous field.
For $\Phi>0$ one has $n_a=0$, so that the index coincides with the
number of zero modes.
\\
The bilayer result of Ref.~\cite{Katsnelson} is based on the property of indices of composed elliptic operators \cite{Palais}. The index is
additive under composition, so that the index of $\Pi_-^{\,2}$ is twice
that of $\Pi_-$, whence $2M$ zero modes for the bilayer on the torus.
The same property gives $\mathrm{ind}\,(\Pi_-^{\,k})=kM$ for a chirally
stacked $k$-layer on the torus, although Ref.~\cite{Katsnelson}
considers only the bilayer.

\subsection{The contrast with the case of the plane}

On the infinite plane, the ellipticity of  operators does not guarantee their Fredholm property \cite{Kai}. The
stability of the index requires the zero-energy level to be isolated
from the rest of the spectrum, as it is on a compact manifold, where the
spectrum is discrete. On the plane, by contrast, the particle is free
far from the region where the field is supported, and a free particle
has states of arbitrarily small energy, corresponding to arbitrarily
long wavelengths. The zero-energy level therefore lies exactly at the
edge of the continuous spectrum. This is a property of the plane and
not of the number of layers: it holds already for $k=1$.

Its consequence is that the solutions of the zero-mode equation split
into two classes according to their behaviour at infinity: those that
decay fast enough to be square integrable, which are genuine bound
states and are counted, and those that decay too slowly or grow, which
belong to the edge of the continuum and are not. The boundary between
the two classes is condition (N), which is set by growth exponents and
not by topology. In the absence of the Fredholm property, no theorem
forces the number of square-integrable zero modes to coincide with the
index. The Aharonov--Casher count is not an index, but an explicit
enumeration, and condition (N) has no counterpart on a compact manifold,
where every smooth solution is automatically square integrable because
the area is finite. The marginal state of
Remark~\ref{rem:integer-flux}, whose norm diverges 
logarithmically, is an example of this situation. It
sits precisely on the boundary between the two classes.

The divergence between the two counts is already visible in the
monolayer, before any layer is added. If we take the flux to be an integer
multiple of $\Phi_0$, as the compactness would require, we have that  
degeneracy  on the torus is $M$, whereas on the plane we obtain $M-1$.  The missing state is the marginal one, $f_b=\bar z^{\,M-1}$,
which behaves as $r^{-1}$ at large distance: its norm diverges
logarithmically on the plane, whereas on the torus there is no large
distance and the state survives.

What Secs.~\ref{sec:bilayer} and \ref{sec:multilayer} show is that this
discrepancy is not a one-off, but grows with the chirality. Each
additional branch $\kappa$ begins one unit higher in the radial exponent
$p=\kappa+m$, and therefore loses one further state at the upper end of
the window \eqref{eq:window-k}. On a compact manifold there is no upper
end to lose states at, and the branches are free to contribute equally.

\subsection{The value of the protected number in the plane and in the torus}

On a compact
manifold the number of zero modes is fixed by the index theorem and
grows linearly with the number of layers, as $kM$. On the infinite
plane, by contrast, the number of square-integrable zero modes grows
more slowly, and saturates at $N(N+1)/2$ once $k\ge N$, whereas the
index count continues to grow linearly with $k$ indefinitely.

Which of the two counts is the physically relevant one depends on the
system under consideration. For a magnetic field localised in a finite
region of an extended sample the plane is the appropriate setting and the states must be
normalisable there, so that \eqref{eq:Dk} applies and the degeneracy is
bounded by \eqref{eq:bound}. For a sample modelled with periodic
boundary conditions, or in the quantum Hall regime where the field fills
the whole sample, the compact count is the relevant one. The two
descriptions agree to leading order whenever the flux is large.

 The bound \eqref{eq:bound} does not weaken the topological
protection of the zero-energy level; it corrects the value of the
protected number. Indeed, the mechanism that makes the degeneracy rigid
operates on the plane exactly as in the monolayer case. Although the
wave functions themselves depend on the detailed profile of the field
through $\lambda(\mathbf r)$, the counting involves only the behaviour
of the solutions at the origin and at infinity.
The field may therefore be deformed at will inside its support, which
is precisely the kind of disorder produced by ripples, and, as long
as $\Phi$ does not cross an integer multiple of $\Phi_0$, the degeneracy
$D_k$ of \eqref{eq:Dk} does not change, branch by branch. What fails on
the plane is not the rigidity of the zero-mode count, but its
identification with the index and, with it, the multiplicativity in the
number of layers. As
in the monolayer case, this protection concerns the vector potential
only: a scalar potential lifts the degeneracy \cite{Kai}, and a uniform
mass term merely 
shifts the whole degenerate level to one gap edge without splitting it.

\section{Conclusions}
\label{sec:conclusions}

We have revisited the counting of zero-energy modes of chirally stacked
multilayer graphene in a perpendicular magnetic field of finite flux
$\Phi$, in the setting originally considered by Aharonov and Casher.

We first analysed the bilayer and then generalised the result to
chirally stacked $k$-layers.
\\
For the bilayer, the number of square-integrable zero modes is
$D_2=2N-1$, where $N$ is the integer part of $\Phi/\Phi_0$, and not
$2N$ as obtained in Ref.~\cite{Kai}. We show that the normalisability criterion bounds the full radial
degree $p=\kappa+m$ of the admissible solutions
$z^{\,\kappa}\bar z^{\,m}e^{-\lambda}$, not the degree $m$ of the
antiholomorphic factor alone. The missing state,
$\psi_b=z\,\bar z^{\,N-1}e^{-\lambda}$, solves the zero-mode equation
and is regular at the origin, but its norm diverges at infinity.

For a chirally stacked $k$-layer, we proceeded in the same way and obtained
\begin{equation}
  D_k \;=\;
  \begin{cases}
    \;kN-\dfrac{k(k-1)}{2} , & k\le N , \\[10pt]
    \;\dfrac{N(N+1)}{2} , & k\ge N ,
  \end{cases}
  \nonumber
\end{equation}
so that each additional layer contributes one zero mode fewer than the
preceding one, and the degeneracy saturates once the number of layers
reaches $N$. The zero-mode degeneracy is therefore bounded by
$N(N+1)/2$, which is a quantity fixed only by the magnetic flux. 
Beyond two layers the degeneracy depends on the stacking
configuration. For Bernal stacking, which decomposes into independent
bilayer blocks (plus a monolayer block for odd $k$), the count is
$D_k^{\rm Bernal}=kN-\lfloor k/2\rfloor$. It is larger than the chiral count
from three layers on, and unbounded, with no saturation.
\\
Finally, we compared our result with the count obtained by Katsnelson
and Prokhorova for the bilayer on a compact manifold. Although the two
counts differ, we showed that there is no contradiction between them. Essentially, the difference lies in the fact that on the plane the elliptic operators lose the Fredholm property. The
$L^2$ counting detaches from the index, and the multiplicativity of the
latter in the number of layers does not hold. The discrepancy is a boundary effect at infinity, already
present in the monolayer at
integer flux.
\\
It is important to note that the bound does not weaken the topological protection of
the zero-energy level, since the degeneracy remains a function of the total
flux alone.

\vspace{0.6cm}

{\bf Acknowledgements}
\\
This work was supported by Universidad Nacional de Río Negro through Research Project PI UNRN 40-B-1286, and by CONICET.

\end{document}